\documentclass[11pt]{article}

\usepackage[margin=1in]{geometry}
\usepackage{amsmath,amssymb,amsthm,mathtools}
\usepackage{microtype}
\usepackage{enumitem}
\usepackage{tikz}
\usetikzlibrary{arrows.meta,calc,decorations.pathreplacing}
\usepackage[colorlinks=true,linkcolor=blue!60!black,citecolor=blue!60!black,urlcolor=blue!60!black]{hyperref}
\usepackage{bookmark}

\newtheorem{theorem}{Theorem}[section]
\newtheorem{proposition}[theorem]{Proposition}
\newtheorem{lemma}[theorem]{Lemma}

\newtheorem{observation}[theorem]{Observation}
\theoremstyle{definition}
\newtheorem{definition}[theorem]{Definition}
\theoremstyle{remark}
\newtheorem{remark}[theorem]{Remark}

\newcommand{\R}{\mathbb{R}}
\newcommand{\Z}{\mathbb{Z}}
\newcommand{\cZ}{\mathcal{Z}}

\title{An Upper Bound of $L^* + \tfrac{5}{4}D$ for the Ring Loading Problem}
\author{Francisco Unda\\[2pt]
{\normalsize Google}\\
{\small\texttt{unda@google.com}}}
\date{}

\begin{document}
\maketitle

\begin{abstract}
In the Ring Loading Problem, nonnegative traffic demands between pairs of nodes on an undirected cycle must be routed unsplittably---either clockwise or counter-clockwise---so as to minimize the maximum edge load. Let $L$ and $L^*$ denote the minimum maximum edge load over all unsplittable and fractional (split) routings, respectively, and let $D$ denote the maximum single demand value. Improving upon the classical $L^* + \frac{3}{2}D$ bound of Schrijver, Seymour, and Winkler (1998), the $L^* + \frac{19}{14}D$ bound of Skutella (2016), and the $L^* + \frac{13}{10}D$ bound of D\"aubel (2022), we prove that every split routing can be converted into an unsplittable routing while increasing the load on any edge by at most $\frac{5}{4}D = 1.25\,D$; in particular, $L \le L^* + \frac{5}{4}D$. After uncrossing parallel demands and normalizing to $D = 1$, if some crossing demand equals $\frac{1}{2}$, a single modified greedy pattern of Skutella (2016) already achieves load increase at most $\frac{5}{4}$. Otherwise, we unwrap forward and backward greedy patterns from the unit strip $[-\frac{1}{2}, \frac{1}{2}]$ onto integer sheets of $\R$ across the $\pm\frac{1}{2}$ seam, establish pairwise lifted non-crossing invariants that certify closeness on $[-\frac{1}{2}, \frac{1}{2}]$, and exhibit an explicit finite family of greedy patterns and splices containing a rounding of load increase at most $\frac{5}{4}$.
\end{abstract}

\section{Introduction}
\label{sec:intro}

The \emph{Ring Loading Problem} is a classic unsplittable multi-commodity routing problem motivated by the design of bidirectional SONET optical rings~\cite{CS94}. We are given an undirected cycle (ring) $G = (V, E)$ on $n\geq 3$ nodes $V = [n] := \{1, \dots, n\}$ numbered clockwise around the cycle, with edge set $E = \{\{i, i+1\} : i \in [n]\}$ (identifying node $n + 1$ with $1$), together with a nonnegative demand $d_{i,j} \ge 0$ for each pair of nodes $1 \le i < j \le n$. Let
\[
  D := \max_{1 \le i < j \le n} d_{i,j}
\]
denote the maximum demand value. An \emph{unsplittable routing} routes each demand $d_{i,j}$ entirely along one of the two paths connecting $i$ and $j$ in $G$ (either clockwise or counter-clockwise); the load of an edge $e \in E$ is the sum of all demands whose chosen path traverses $e$, and $L$ denotes the minimum over all unsplittable routings of the maximum edge load. In the relaxed \emph{split routing} problem, each demand $d_{i,j}$ may be split into two nonnegative parts routed clockwise and counter-clockwise, and $L^*$ denotes the minimum maximum edge load over all split routings. Clearly $L^* \le L$.

In a foundational work, Schrijver, Seymour, and Winkler~\cite{SSW98} proved that every split routing can be rounded while increasing any edge load by at most $\frac{3}{2}D$, and constructed a split routing whose unsplittable rounding must increase some edge's load by at least $\frac{101}{100}D$, while still conjecturing $L \leq L^* + D$ for optimal loads. Nearly two decades later, Skutella~\cite{Sku16} introduced a geometric framework based on \emph{greedy patterns} and the splicing of \emph{$\varepsilon$-close patterns}, improving the upper bound to
\[
  L \le L^* + \frac{19}{14}D \approx L^* + 1.357\,D
\]
and first disproved the upper bound $L \leq L^* + D$ by constructing instances with $L = L^* + \frac{11}{10}D$. Building on Skutella's pattern machinery, D\"aubel~\cite{Dau22} analyzed chains of mutually induced forward and backward greedy patterns to establish the current best upper bound,
\[
  L \le L^* + \frac{13}{10}D = L^* + 1.3\,D.
\] 
D\"aubel also proved an embedding lemma lifting any pairwise crossing split-routing lower bound to a Ring Loading instance with the same $L - L^*$ gap. Finally, Georgiev, G\'omez-Serrano, Tao, and Wagner~\cite{GGTW26} constructed a
15-demand pairwise crossing instance forcing a load change greater than $1.119\,D$. Following~\cite{GGTW26}, computational certificates reaching $\frac{9}{8}D$ were also independently reported online.\footnote{See e.g.\ Issue~\#12 on the AlphaEvolve problem repository (\url{https://github.com/google-deepmind/alphaevolve_repository_of_problems/issues/12}).}
Narrowing the remaining gap between $\frac{9}{8}D$ and $\frac{13}{10}D$ has remained open.

\subsection{Main Result and Proof Overview}

In this paper, we improve the additive upper bound from $\frac{13}{10}D$ to $\frac{5}{4}D = 1.25\,D$.

\begin{theorem}
\label{thm:main}
Any split routing solution to the Ring Loading Problem can be converted into an unsplittable routing while increasing the load on any edge by at most $\frac{5}{4}D$. In particular, $L \le L^* + \frac{5}{4}D$.
\end{theorem}

\paragraph{Overview of the proof.}
By the standard uncrossing reduction of Schrijver, Seymour, and Winkler~\cite{SSW98} and scaling by $D$, we may assume $D = 1$ and restrict to $m \ge 1$ pairwise crossing demands $d_i = u_i + v_i \le 1$ ($i \in [m]$) on a $2m$-node cycle, where $u_i, v_i \ge 0$ are the clockwise and counter-clockwise split flows. Rounding choices correspond to step vectors $z \in \prod_{i=1}^m \{v_i, -u_i\}$, which trace \emph{patterns} $p(k) = x + \sum_{j=1}^k z_j$ ($0 \le k \le m$). Translating the unit-width strip $[0, 1]$ of~\cite{Sku16,Dau22} by $-\frac{1}{2}$ to the symmetric unit strip $[-\frac{1}{2}, \frac{1}{2}]$, any unit-strip pattern from $x = p(0)$ to $w = p(m)$ increases edge loads by at most $1 + |x + w|$ (Lemma~\ref{lem:single-pattern}), and splicing two unit-strip patterns $p_a, p_b$ at step $k$ increases edge loads by at most $1 + |p_b(k) - p_a(k)| + |x_a + w_b|$ (Lemma~\ref{lem:splice}).

If some crossing demand satisfies $d_{i_0} = \frac{1}{2}$, Skutella's single-demand bound~\cite[Lemma~3.1]{Sku16} already yields a modified greedy pattern of load increase at most $\frac{3}{2} - \frac{1}{2}\min(d_{i_0}, 1 - d_{i_0}) = \frac{5}{4}$ (Lemma~\ref{lem:exists-half}). Thus we may assume $d_i \ne \frac{1}{2}$ for every $i \in [m]$, so, following~\cite{Sku16,Dau22}, the parameter
\[
  \delta := \max_{i \in [m]} \min(d_i, 1 - d_i)
\]
satisfies $0 \le \delta < \frac{1}{2}$, leaving strictly positive slack $\gamma := \frac{1}{4} - \frac{\delta}{2} > 0$. Notice that on $[-\frac{1}{2}, \frac{1}{2}]$, a small demand ($d_j < \frac{1}{2}$) has step difference $v_j - (-u_j) = d_j \le \delta$, whereas a large demand ($d_j > \frac{1}{2}$) has step difference $v_j - (-u_j) = d_j > \frac{1}{2}$, yet shifting the $-u_j$ step by $+1$ yields $1 - u_j$, within $(1 - u_j) - v_j = 1 - d_j \leq \delta$ of $+v_j$.

To treat all $m$ demands uniformly and obtain pairwise rather than three-pattern closeness guarantees, we \emph{unwrap} patterns from $[-\frac{1}{2}, \frac{1}{2}]$ onto $\R$ by adding $+1$ to the step $-u_j$ whenever $d_j > \frac{1}{2}$. In these lifted coordinates, the two available increments at every step differ by at most $\min(d_j, 1 - d_j) \le \delta$, and any pattern $p$ has a unique \emph{lift} $P$ once its value is pinned at step~$0$ or step~$m$. Given lifts $P$ of a forward greedy pattern $p$ starting in $(-\frac{1}{2}, \frac{1}{2})$ and $Q$ of a backward greedy pattern $q$, if $p$ and $q$ are not $\frac{\delta}{2}$-close, then for a unique integer $\ell \in \Z$ we have $\ell < Q(k) - P(k) < \ell + 1$ for all $k$. Likewise, for two backward greedy patterns $q_a, q_b$ with $0 < q_b(m) - q_a(m) < 1 - \frac{\delta}{2}$ and lifts $Q_a, Q_b$ aligned at step~$m$ ($Q_b(m) - Q_a(m) = q_b(m) - q_a(m)$), $q_a$ and $q_b$ are not $\frac{\delta}{2}$-close if and only if $\frac{\delta}{2} < Q_b(k) - Q_a(k) < 1 - \frac{\delta}{2}$ for all $k$. In either case, any crossing of the lifted trajectories between steps $0$ and $m$ certifies $\frac{\delta}{2}$-closeness (Lemmas~\ref{lem:fb-unit} and~\ref{lem:bb-collar}).

We then construct an explicit finite family of candidate routings around a backward greedy pattern $p_0$ ending at $0$. If $|p_0(0)| \le \frac{1}{4}$, $p_0$ itself suffices; otherwise, by symmetry we may assume $x_0 := p_0(0) \in (\frac{1}{4}, \frac{1}{2}]$. Let $P_0$ be the lift of $p_0$ starting at $P_0(0) = x_0$, and let $\ell_0 := P_0(m) \in \Z$ be its integer endpoint. Choosing $K \ge 1$ so that $\Delta := \frac{x_0}{2K + 1} \le \frac{1}{4} - \frac{\delta}{2}$, define $a_r := (2r + 1)\Delta$ and $b_r := -2r\Delta$ for $0 \le r \le K$. We form $2K + 1$ greedy patterns and their lifts: backward greedy patterns $p_{2r}$ ($0 \le r \le K$) ending at $b_r$ with lifts $P_{2r}$ ending at $\ell_0 + b_r$ (consistent with $P_0$), and forward greedy patterns $p_{2r+1}$ ($0 \le r < K$) starting at $a_r$ with lifts $P_{2r+1}$ starting at $a_r$. If $P_{2K}(0) \ge x_0 = P_0(0)$, then $P_{2K}$ crosses $P_0$, so $(p_0, p_{2K})$ is $\frac{\delta}{2}$-close and its splice achieves load increase at most $\frac{5}{4}$. Otherwise $P_{2K}(0) < a_K$ while $P_0(0) > a_0$, yielding a transition point $0 \le r < K$ with $P_{2r}(0) \ge a_r$ and $P_{2r+2}(0) < a_{r+1}$. At this single index, either $p_{2r+2}$ achieves $\frac{5}{4}$ directly, or $P_{2r+1}$ starts at $a_r$ sandwiched between $P_{2r+2}(0)$ and $P_{2r}(0)$---forcing it at step $m$ either to stay in $[\ell_0 + b_{r+1}, \ell_0 + b_r]$ (where $p_{2r+1}$ achieves $\frac{5}{4}$) or to cross one of $P_{2r}, P_{2r+2}$ (where splicing achieves $\frac{5}{4}$).

\paragraph{Formal verification and open problem.}
The rounding theorem for pairwise crossing demands (establishing the existence of a feasible step vector $z \in \cZ(u, v)$ of load change at most $\frac{5}{4}$ across Sections~\ref{sec:prelim}--\ref{sec:proof}) has been formally verified in the Lean~4 theorem prover~\cite{Lean4} using the Mathlib library~\cite{Mathlib}. Closing the remaining gap between the $L^* + \frac{9}{8}D$ lower bounds noted above and the upper bound of $L^* + \frac{5}{4}D$ in Theorem~\ref{thm:main} remains an open problem.

\section{Preliminaries and Patterns on the Unit Strip}
\label{sec:prelim}

In this section we review the classical reduction to pairwise crossing demands~\cite{SSW98} and the pattern machinery of Skutella~\cite{Sku16} and D\"aubel~\cite{Dau22}, translated from $[0, 1]$ to the symmetric unit strip $[-\frac{1}{2}, \frac{1}{2}]$.

\subsection{Reduction to Pairwise Crossing Demands and Ring Symmetries}
\label{subsec:reduction}

Assume $D > 0$, otherwise $L=L^*=0$. Now, dividing all demands and loads by $D$ we can assume $D = 1$. Recall from~\cite{SSW98,Sku16,Dau22} that two demands $d_{i,j}$ and $d_{k,\ell}$ on the cycle $G = (V, E)$ are \emph{parallel} if $G$ contains edge-disjoint paths connecting $i$ to $j$ and $k$ to $\ell$, and \emph{crossing} otherwise.

\begin{observation}[Schrijver, Seymour, and Winkler~\cite{SSW98}]
\label{obs:uncrossing}
Given a split routing of two parallel demands, the routing can be altered so that at most one of the two demands is routed splittably, without increasing the load on any edge of $G$.
\end{observation}

Following~\cite{SSW98} (see also~\cite{Sku16,Dau22}), starting from any split routing we repeatedly apply Observation~\ref{obs:uncrossing} until all remaining split demands are pairwise crossing. Note that distinct crossing split demands share no endpoints. Fixing the routes of all unsplittably routed demands and suppressing nodes incident to no remaining split demand reduces $G$ to a cycle of $n = 2m$ nodes ($m \ge 1$), numbered $1, 2, \dots, 2m$ clockwise, with $m$ pairwise crossing split demands $d_i := d_{i, i+m} > 0$ for $i \in [m]$. Every original edge experiences the same net load change as the edge it was merged into.

For each $i \in [m]$, let $u_i \ge 0$ denote the part of $d_i$ routed clockwise along the path $i, i+1, \dots, i+m$, and let $v_i \ge 0$ denote the part routed counter-clockwise along $i, i-1, \dots, i + m$ (modulo $2m$), so that
\begin{equation}
\label{eq:uv-cond}
  u_i \ge 0, \qquad v_i \ge 0, \qquad d_i := u_i + v_i \le 1 \qquad (i \in [m]).
\end{equation}
Rounding demand $i$ unsplittably to its clockwise path changes its load contribution by $+v_i$ on every edge of the clockwise half-ring from $i$ to $i+m$ and by $-v_i$ on every edge of the complementary counter-clockwise half-ring; rounding demand $i$ counter-clockwise changes its load contribution by $-u_i$ on the clockwise half-ring and by $+u_i$ on the complement. Thus unsplittable roundings correspond bijectively to feasible step vectors
\[
  z = (z_1, \dots, z_m) \in \cZ(u, v) := \prod_{i=1}^m \{v_i, -u_i\}.
\]
On the edge $e_i := \{i - 1, i\}$ ($i \in [m]$, identifying node $0$ with $2m$), every demand $j < i$ traverses $e_i$ clockwise and every demand $j \ge i$ traverses $e_i$ counter-clockwise, giving net load change
\begin{equation}
\label{eq:load-change}
  \sum_{j=1}^{i-1} z_j - \sum_{j=i}^m z_j \qquad (i \in [m]),
\end{equation}
while on the antipodal edge $e_{i+m} := \{i + m - 1, i + m\}$ the net load change is $-\bigl(\sum_{j=1}^{i-1} z_j - \sum_{j=i}^m z_j\bigr)$. Accordingly, we say that $z \in \R^m$ (or a pattern with step vector $z$) has \emph{load change at most $B$} if $\bigl|\sum_{j=1}^{i-1} z_j - \sum_{j=i}^m z_j\bigr| \le B$ for all $i \in [m]$; for $z \in \cZ(u, v)$, the corresponding unsplittable routing changes the load on every edge of $G$ by at most $B$. Theorem~\ref{thm:main} thus reduces to proving that for every $m \ge 1$ and $u, v \in \R_{\ge 0}^m$ satisfying~\eqref{eq:uv-cond}, there exists $z \in \cZ(u, v)$ of load change at most $\frac{5}{4}$.

Geometrically, rotating the starting node $1$ by one step clockwise around the $2m$-node cycle and rotating the cycle by $m$ steps correspond to two symmetries of $(u, v)$ that preserve feasibility and maximum edge load change.

\begin{lemma}[Ring Symmetries]
\label{lem:symmetries}
Let $u, v \in \R_{\ge 0}^m$ and $B \ge 0$.
\begin{enumerate}[label=(\roman*)]
  \item \emph{(Skew-cyclic rotation)} Define $(u', v') \in \R_{\ge 0}^m \times \R_{\ge 0}^m$ by $(u'_j, v'_j) := (u_{j+1}, v_{j+1})$ for $1 \le j \le m - 1$ and $(u'_m, v'_m) := (v_1, u_1)$, so $d'_j = d_{j+1}$ ($j < m$) and $d'_m = d_1$. If $z' \in \cZ(u', v')$ has load change at most $B$, then $z := (-z'_m, z'_1, \dots, z'_{m-1}) \in \cZ(u, v)$ also has load change at most $B$.
  \item \emph{(Antipodal swap)} If $z' \in \cZ(v, u)$ has load change at most $B$, then $z := -z' \in \cZ(u, v)$ also has load change at most $B$.
\end{enumerate}
\end{lemma}

\begin{proof}
For~(i), $z'_m \in \{v'_m, -u'_m\} = \{u_1, -v_1\}$ implies $z_1 = -z'_m \in \{v_1, -u_1\}$, so $z \in \cZ(u, v)$. Direct summation gives $-\sum_{j=1}^m z_j = z'_m - \sum_{j=1}^{m-1} z'_j = -\bigl(\sum_{j=1}^{m-1} z'_j - z'_m\bigr)$ at $i = 1$ and $\sum_{j=1}^{i-1} z_j - \sum_{j=i}^m z_j = -z'_m + \sum_{j=1}^{i-2} z'_j - \sum_{j=i-1}^{m-1} z'_j = \sum_{j=1}^{i-2} z'_j - \sum_{j=i-1}^m z'_j$ for $2 \le i \le m$, so the set of absolute values $\bigl|\sum_{j=1}^{i-1} z_j - \sum_{j=i}^m z_j\bigr|$ ($i \in [m]$) coincides with that of $z'$. For~(ii), $-\cZ(v, u) = \cZ(u, v)$ and negating $z'$ negates each sum in~\eqref{eq:load-change}.
\end{proof}

\subsection{Symmetric-Strip Patterns and Splicing \texorpdfstring{$\varepsilon$}{epsilon}-Close Patterns}
\label{subsec:patterns}

Following Skutella~\cite{Sku16} and D\"aubel~\cite{Dau22}, we interpret a step vector $z \in \cZ(u, v)$ geometrically as a cumulative trajectory, or \emph{pattern}, living in a bounded strip.

\begin{definition}[Patterns, unit strip, and $\varepsilon$-closeness]
\label{def:pattern}
Given $z \in \R^m$ and a starting point $x \in \R$, $p = p_{z,x} : \{0, 1, \dots, m\} \to \R$ is defined by
\[
  p(0) := x, \qquad p(k) := x + \sum_{j=1}^k z_j \quad (1 \le k \le m),
\]
with endpoint $w := p(m) = x + \sum_{j=1}^m z_j$. We say that $p$ is a pattern for $(u,v)$ if $z \in \cZ(u,v)$ and we say that $p$ is a \emph{unit-strip pattern} if
\[
  p(k) \in \bigl[-\tfrac{1}{2}, \tfrac{1}{2}\bigr] \qquad \text{for all } k \in \{0, 1, \dots, m\}.
\]
For $\varepsilon \ge 0$, two patterns $p_a$ and $p_b$ are \emph{$\varepsilon$-close} if $|p_b(k) - p_a(k)| \le \varepsilon$ for at least one index $k \in \{0, 1, \dots, m\}$.
\end{definition}

\begin{remark}
In~\cite{Sku16,Dau22}, unit-width patterns are parameterized on $[0, 1]$, where reflection across the center $\frac{1}{2}$ takes the form $\bar{w} = 1 - w$ and the single-pattern load bound reads $1 + |x + w - 1|$. Translating $[0, 1]$ by $-\frac{1}{2}$ to $[-\frac{1}{2}, \frac{1}{2}]$ centers the strip at $0$, simplifying reflection to $-w$ and the load bound to $1 + |x + w|$.
\end{remark}

\begin{lemma}[Strip Load Bound; Skutella~\cite{Sku16}, cf.~{\cite[Observation~2]{Dau22}}]
\label{lem:single-pattern}
For every $z \in \R^m$, $x \in \R$, and $i \in [m]$, the pattern $p = p_{z,x}$ with endpoint $w = p(m)$ satisfies
\begin{equation}
\label{eq:cut-identity}
  \sum_{j=1}^{i-1} z_j - \sum_{j=i}^m z_j = 2 p(i - 1) - (x + w).
\end{equation}
Consequently, if $|p(k)| \le M$ for all $k \in \{0, 1, \dots, m\}$, then $z$ has load change at most $2M + |x + w|$; in particular, every unit-strip pattern has load change at most $1 + |x + w|$.
\end{lemma}

\begin{proof}
Subtracting $w - p(i - 1) = \sum_{j=i}^m z_j$ from $p(i - 1) - x = \sum_{j=1}^{i-1} z_j$ gives~\eqref{eq:cut-identity}, whence $\bigl|\sum_{j=1}^{i-1} z_j - \sum_{j=i}^m z_j\bigr| \le 2|p(i - 1)| + |x + w| \le 2M + |x + w|$ for every $i \in [m]$. Setting $M = \frac{1}{2}$ gives the unit-strip bound.
\end{proof}

\begin{lemma}[Splicing $\varepsilon$-Close Patterns; Skutella~\cite{Sku16}, cf.~{\cite[Lemma~1]{Dau22}}]
\label{lem:splice}
Let $p_a = p_{z^{(a)}, x_a}$ (ending at $w_a$) and $p_b = p_{z^{(b)}, x_b}$ (ending at $w_b$) be unit-strip patterns for $(u, v)$. For any index $k \in \{0, 1, \dots, m\}$, set $\theta := p_b(k) - p_a(k)$ and define the spliced vector $z \in \cZ(u, v)$ by $z_j := z^{(a)}_j$ for $1 \le j \le k$ and $z_j := z^{(b)}_j$ for $k < j \le m$. Then $p := p_{z, x_a + \theta/2}$ satisfies $|p(r)| \le \frac{1}{2} + \frac{|\theta|}{2}$ for all $r \in \{0, 1, \dots, m\}$ and $p(0) + p(m) = x_a + w_b$, so $z$ has load change at most $1 + |p_b(k) - p_a(k)| + |x_a + w_b|$.
In particular, if $p_a$ and $p_b$ are $\varepsilon$-close, there exists $z \in \cZ(u, v)$ of load change at most $1 + \varepsilon + |x_a + w_b|$.
\end{lemma}

\begin{proof}
By definition of $z$, $p(r) = p_a(r) + \frac{\theta}{2}$ for $0 \le r \le k$ and $p(r) = p_b(r) - \frac{\theta}{2}$ for $k \le r \le m$. Since $|p_a(r)|, |p_b(r)| \le \frac{1}{2}$, we have $|p(r)| \le \frac{1}{2} + \frac{|\theta|}{2}$ for all $r$, while $p(0) + p(m) = (x_a + \frac{\theta}{2}) + (w_b - \frac{\theta}{2}) = x_a + w_b$. Lemma~\ref{lem:single-pattern} with $M = \frac{1}{2} + \frac{|\theta|}{2}$ therefore gives load change at most $1 + |\theta| + |x_a + w_b|$.
\end{proof}

\subsection{Greedy Patterns and Skutella's Single-Demand Bound}
\label{subsec:greedy}

From a position $y = p(j - 1) \in [-\frac{1}{2}, \frac{1}{2}]$, stepping by $+v_j$ stays in $[-\frac{1}{2}, \frac{1}{2}]$ if and only if $y \le \frac{1}{2} - v_j$, while stepping by $-u_j$ stays in $[-\frac{1}{2}, \frac{1}{2}]$ if and only if $y \ge -\frac{1}{2} + u_j$. When $u_j + v_j \le 1$, both steps keep the pattern in $[-\frac{1}{2}, \frac{1}{2}]$ on the overlap interval
\[
  I_j^{\mathrm{fwd}} := \bigl[-\tfrac{1}{2} + u_j,\; \tfrac{1}{2} - v_j\bigr],
\]
which has width $1 - d_j$ and midpoint $\frac{u_j - v_j}{2}$. Similarly, stepping backward from $y' = p(j) \in [-\frac{1}{2}, \frac{1}{2}]$ to $y' - z_j \in [-\frac{1}{2}, \frac{1}{2}]$ permits both choices on $I_j^{\mathrm{bwd}} := [-\frac{1}{2} + v_j, \frac{1}{2} - u_j]$, centered at $\frac{v_j - u_j}{2}$. Following~\cite{Sku16,Dau22}, a \emph{greedy pattern} splits this overlap interval at its exact midpoint (equivalently, chooses $z_j$ to stay as close to $0$ as possible), allowing either choice at the midpoint itself.

\begin{definition}[Forward and backward greedy patterns]
\label{def:greedy}
Let $u, v \in \R_{\ge 0}^m$ and let $p = p_{z,x}$ be a pattern with $z \in \cZ(u, v)$.
\begin{enumerate}[label=(\roman*)]
  \item Given $x \in [-\frac{1}{2}, \frac{1}{2}]$, $p$ is a \emph{forward greedy pattern starting at $x$} if $p(0) = x$ and, for every $j \in [m]$, either
  \[
    z_j = +v_j \;\text{ and }\; p(j - 1) \le \frac{u_j - v_j}{2},
    \qquad\text{or}\qquad
    z_j = -u_j \;\text{ and }\; p(j - 1) \ge \frac{u_j - v_j}{2}.
  \]
  \item Given $w \in [-\frac{1}{2}, \frac{1}{2}]$, $p$ is a \emph{backward greedy pattern ending at $w$} if $p(m) = w$ and, for every $j \in [m]$, either
  \[
    z_j = -u_j \;\text{ and }\; p(j) \le \frac{v_j - u_j}{2},
    \qquad\text{or}\qquad
    z_j = +v_j \;\text{ and }\; p(j) \ge \frac{v_j - u_j}{2}.
  \]
\end{enumerate}
\end{definition}

Forward greedy patterns starting at any $x \in [-\frac{1}{2}, \frac{1}{2}]$ and backward greedy patterns ending at any $w \in [-\frac{1}{2}, \frac{1}{2}]$ always exist (for instance, by breaking midpoint ties with $\le$).

\begin{lemma}[Confinement and Negation Symmetry; cf.~\cite{Sku16,Dau22}]
\label{lem:greedy-basic}
Let $u, v \in \R_{\ge 0}^m$ satisfy $u_j + v_j \le 1$ for all $j \in [m]$.
\begin{enumerate}[label=(\roman*)]
  \item Every forward greedy pattern starting at $x \in [-\frac{1}{2}, \frac{1}{2}]$ and every backward greedy pattern ending at $w \in [-\frac{1}{2}, \frac{1}{2}]$ is a unit-strip pattern for $(u, v)$.
  \item If $p = p_{z,x}$ is a forward greedy pattern starting at $x$ (respectively, a backward greedy pattern ending at $w$) for $(u, v)$, then $-p = p_{-z,-x}$ is a forward greedy pattern starting at $-x$ (respectively, a backward greedy pattern ending at $-w$) for $(v, u)$.
\end{enumerate}
\end{lemma}

\begin{proof}
For~(i), since $u_j + v_j \le 1$, the midpoint $\frac{u_j - v_j}{2}$ lies in $I_j^{\mathrm{fwd}} = [-\frac{1}{2} + u_j, \frac{1}{2} - v_j]$, so $p(j - 1) \in [-\frac{1}{2}, \frac{1}{2}]$ implies $p(j - 1) + v_j \in [-\frac{1}{2}, \frac{1}{2}]$ whenever $p(j - 1) \le \frac{u_j - v_j}{2} \le \frac{1}{2} - v_j$, and $p(j - 1) - u_j \in [-\frac{1}{2}, \frac{1}{2}]$ whenever $p(j - 1) \ge \frac{u_j - v_j}{2} \ge -\frac{1}{2} + u_j$; backward induction using $\frac{v_j - u_j}{2} \in I_j^{\mathrm{bwd}}$ is identical. For~(ii), negating positions and steps maps $+v_j \mapsto -v_j$ and $-u_j \mapsto +u_j$, and reverses inequalities against $\frac{u_j - v_j}{2} = -\frac{v_j - u_j}{2}$, matching Definition~\ref{def:greedy} for $(v, u)$.
\end{proof}

Finally, Skutella~\cite[Lemma~3.1]{Sku16} proved that if an instance contains a crossing demand $d_{i_0}$ with $\delta_{i_0} := \min(d_{i_0}, 1 - d_{i_0})$, rotating $i_0$ to position $m$ and running a single modified greedy pattern yields load increase at most $\frac{3}{2} - \frac{1}{2}\delta_{i_0}$. We include the short proof for the $\delta_{i_0} = \frac{1}{2}$ case ($d_{i_0} = \frac{1}{2}$), which handles any demand of size $\frac{1}{2}$.

\begin{lemma}[Single-Demand Bound at $\frac{1}{2}$; cf.~Skutella~{\cite[Lemma~3.1]{Sku16}}]
\label{lem:exists-half}
Let $u, v \in \R_{\ge 0}^m$ satisfy $u_i + v_i \le 1$ for all $i \in [m]$. If $u_{i_0} + v_{i_0} = \frac{1}{2}$ for some $i_0 \in [m]$, then there exists $z \in \cZ(u, v)$ of load change at most $\frac{5}{4}$.
\end{lemma}

\begin{proof}
Applying skew-cyclic rotation (Lemma~\ref{lem:symmetries}(i)) $i_0$ times, we may assume $u_m + v_m = \frac{1}{2}$. Set $x := \frac{u_m - v_m}{2} \in [-\frac{1}{4}, \frac{1}{4}] \subset [-\frac{1}{2}, \frac{1}{2}]$, let $p_{\mathrm{pre}}$ be a forward greedy pattern starting at $x$, and set $y := p_{\mathrm{pre}}(m - 1) \in [-\frac{1}{2}, \frac{1}{2}]$ (Lemma~\ref{lem:greedy-basic}(i)). Define $p$ from $p(0) := x$ by following $p_{\mathrm{pre}}$ for $1 \le j \le m - 1$ and setting $z_m := +v_m$ if $y \le 0$ and $z_m := -u_m$ if $y > 0$, with endpoint $w := p(m) = y + z_m$. Since $0 \le u_m, v_m \le \frac{1}{2}$ and $\frac{u_m + v_m}{2} = \frac{1}{4}$ we have:
\begin{itemize}[leftmargin=1.5em]
  \item if $y \in [-\frac{1}{2}, 0]$, then $w = y + v_m \in [-\frac{1}{2}, \frac{1}{2}]$ and $x + w = y + \frac{u_m + v_m}{2} = y + \frac{1}{4} \in [-\frac{1}{4}, \frac{1}{4}]$;
  \item if $y \in (0, \frac{1}{2}]$, then $w = y - u_m \in (-\frac{1}{2}, \frac{1}{2}]$ and $x + w = y - \frac{u_m + v_m}{2} = y - \frac{1}{4} \in (-\frac{1}{4}, \frac{1}{4}]$.
\end{itemize}
Thus $p$ is a unit-strip pattern with $|x + w| \le \frac{1}{4}$, so Lemma~\ref{lem:single-pattern} gives load change at most $1 + |x + w| \le \frac{5}{4}$.
\end{proof}

\section{Lifted Greedy Patterns and Non-Crossing Invariants}
\label{sec:lifted}

In view of Lemma~\ref{lem:exists-half}, we assume throughout Sections~\ref{sec:lifted} and~\ref{sec:proof} that $m \geq 1$, and $u, v \in \R_{\ge 0}^m$ satisfy $d_j := u_j + v_j \le 1$ and $d_j \ne \frac{1}{2}$ for every $j \in [m]$, and, following~\cite{Sku16,Dau22}, define
\begin{equation}
\label{eq:delta}
  \delta := \max_{j \in [m]} \min(d_j, 1 - d_j) \in \bigl[0, \tfrac{1}{2}\bigr).
\end{equation}
By definition, $\delta_j := \min(d_j, 1 - d_j) \le \delta$ for every $j \in [m]$, and $\delta$ is invariant under swapping $(u, v) \leftrightarrow (v, u)$.

\subsection{Unwrapping the Unit Strip Onto \texorpdfstring{$\R$}{R}}
\label{subsec:unwrap}

On the unit strip $[-\frac{1}{2}, \frac{1}{2}]$, a small demand ($d_j < \frac{1}{2}$) offers two step choices $+v_j$ and $-u_j$ that differ by $d_j = \delta_j \le \delta$. By contrast, a large demand ($d_j > \frac{1}{2}$) has $v_j - (-u_j) = d_j > \frac{1}{2}$, so two patterns taking opposite choices jump far apart on $[-\frac{1}{2}, \frac{1}{2}]$. However, if we identify $+\frac{1}{2}$ with $-\frac{1}{2}$ and unwrap the resulting unit circle onto $\R$ by adding $+1$ whenever a large demand takes the step $-u_j$, the lifted step becomes $1 - u_j \geq 0$, which differs from $+v_j$ by only $(1 - u_j) - v_j = 1 - d_j = \delta_j \le \delta$ (Figure~\ref{fig:unwrapping}).

\begin{figure}[t]
\centering
\begin{tikzpicture}[>=Latex, font=\small]
  \begin{scope}[xshift=0cm]
    \fill[gray!8] (0,-1.4) rectangle (3.9,1.4);
    \draw[dashed, gray!70, thick] (0,1.4) -- (3.9,1.4);
    \draw[dashed, gray!70, thick] (0,-1.4) -- (3.9,-1.4);
    \draw[gray!45] (0,0) -- (3.9,0);
    \draw[->, thick] (0,-1.85) -- (0,2.05) node[above] {$p(k)$};
    \draw[->, thick] (-0.2,-1.4) -- (4.35,-1.4);

    \node[left] at (-0.08,1.4) {$+\tfrac{1}{2}$};
    \node[left] at (-0.08,0) {$0$};
    \node[left] at (-0.08,-1.4) {$-\tfrac{1}{2}$};

    \draw (1.15,-1.48) -- (1.15,-1.32) node[below=4pt] {$j-1$};
    \draw (3.45,-1.48) -- (3.45,-1.32) node[below=4pt] {$j$};

    \coordinate (Y0) at (1.15,0.08);
    \coordinate (Yp) at (3.45,1.18);
    \coordinate (Ym) at (3.45,-1.18);

    \draw[thick, blue!70!black, ->] (Y0) -- node[above left=-1pt] {$+v_j$} (Yp);
    \draw[thick, red!75!black, ->] (Y0) -- node[below left=-1pt] {$-u_j$} (Ym);

    \fill[black] (Y0) circle (2pt);
    \fill[blue!70!black] (Yp) circle (2pt);
    \fill[red!75!black] (Ym) circle (2pt);

    \draw[decorate, decoration={brace, amplitude=4pt}, gray!80!black]
      (4.02,1.18) -- (4.02,-1.18) node[midway, right=5pt] {\footnotesize $d_j > \tfrac{1}{2}$};

    \node[align=center] at (2.25,-2.45) {\textbf{(a)} Large demand ($d_j > \tfrac{1}{2}$) on $\bigl[-\tfrac{1}{2}, \tfrac{1}{2}\bigr]$};
  \end{scope}

  \begin{scope}[xshift=7.3cm]
    \fill[gray!8] (0,-1.425) rectangle (3.9,0.225);
    \fill[blue!4] (0,0.225) rectangle (3.9,1.875);

    \draw[dashed, gray!70, thick] (0,-1.425) -- (3.9,-1.425);
    \draw[dashed, black!65, thick] (0,0.225) -- (3.9,0.225);
    \node[fill=white, text=black!75, inner sep=1.2pt, font=\scriptsize] at (0.72,0.225) {seam $\tfrac{1}{2}$};
    \draw[dashed, gray!70, thick] (0,1.875) -- (3.9,1.875);

    \draw[->, thick] (0,-1.85) -- (0,2.2) node[above] {$P(k) \in \R$};
    \draw[->, thick] (-0.2,-1.425) -- (4.35,-1.425);

    \node[left] at (-0.08,-1.425) {$-\tfrac{1}{2}$};
    \node[left] at (-0.08,-0.60) {$0$};
    \node[left] at (-0.08,0.225) {$+\tfrac{1}{2}$};
    \node[left] at (-0.08,1.05) {$1$};
    \node[left] at (-0.08,1.875) {$+\tfrac{3}{2}$};

    \node[text=gray!75!black, font=\footnotesize] at (0.68,-1.15) {sheet $0$};
    \node[text=blue!55!black, font=\footnotesize] at (0.68,1.60) {sheet $1$};

    \draw (1.15,-1.505) -- (1.15,-1.345) node[below=4pt] {$j-1$};
    \draw (3.45,-1.505) -- (3.45,-1.345) node[below=4pt] {$j$};

    \coordinate (LY0) at (1.15,-0.52);
    \coordinate (LYp) at (3.45,0.04);
    \coordinate (LYm) at (3.45,0.62);
    \coordinate (LYghost) at (3.45,-1.03);

    \draw[densely dotted, red!45] (LY0) -- (LYghost);
    \draw[->, densely dashed, red!55] (LYghost) -- node[pos=0.22, right=1.5pt, font=\scriptsize] {$+1$} (LYm);
    \draw[thick, blue!70!black, ->] (LY0) -- node[pos=0.52, below=2pt] {$+v_j$} (LYp);
    \draw[thick, red!75!black, ->] (LY0) -- node[pos=0.72, above left=0.5pt] {$1 - u_j$} (LYm);

    \fill[black] (LY0) circle (2pt);
    \fill[blue!70!black] (LYp) circle (2pt);
    \fill[red!75!black] (LYm) circle (2pt);

    \draw[decorate, decoration={brace, amplitude=3.5pt}, gray!80!black]
      (4.02,0.62) -- (4.02,0.04) node[midway, right=5pt] {\footnotesize $1 - d_j \le \delta$};

    \node[align=center] at (2.25,-2.45) {\textbf{(b)} Unwrapped onto sheets of $\R$ ($\widetilde{z}_j = 1 - u_j$)};
  \end{scope}
\end{tikzpicture}
\caption{Unwrapping a large-demand step ($d_j = u_j + v_j > \frac{1}{2}$). \textbf{(a)}~On $[-\frac{1}{2}, \frac{1}{2}]$, the choices $+v_j$ and $-u_j$ diverge by $d_j$. \textbf{(b)}~Adding $+1$ carries the $-u_j$ step across the $+\frac{1}{2}$ seam onto sheet~$1$ as $\widetilde{z}_j = 1 - u_j$, within $1 - d_j \le \delta$ of $+v_j$.}
\label{fig:unwrapping}
\end{figure}

\begin{definition}[Lifted steps and lifted patterns]
\label{def:lifted}
For each demand $j \in [m]$ and step choice $z_j \in \{v_j, -u_j\}$, define the \emph{lifted step}
\[
  \widetilde{z}_j := 
  \begin{cases}
      z_j + 1 & \text{if } d_j > \tfrac{1}{2} \text { and } z_j = -u_j, \\
      z_j & \text{otherwise.}
  \end{cases}
\]
A \emph{lift} of a pattern $p = p_{z,x}$ ($z \in \cZ(u,v)$) is any function $P : \{0, 1, \dots, m\} \to \R$ satisfying 
\[ P(k) \equiv p(k) \pmod{1} \quad (0 \le k \le m) \qquad\text{and}\qquad P(j) - P(j-1) = \widetilde{z}_j \quad (j \in [m]).\]
\end{definition}
Throughout Sections~\ref{sec:lifted} and~\ref{sec:proof}, we denote patterns on $[-\frac{1}{2}, \frac{1}{2}]$ by lowercase letters ($p,q,p_i$) and their lifts to $\R$ by the corresponding uppercase letters ($P, Q, P_i$). Since $d_j > \frac{1}{2}$ forces $v_j \ne -u_j$, the lifted step is well-defined and satisfies $\widetilde{z}_j \equiv z_j \pmod{1}$. Consequently, specifying $P(k_0) \in p(k_0) + \Z$ at any single index $k_0 \in \{0, \dots, m\}$ (for instance $k_0=0$ or $k_0=m$) uniquely determines a lift $P$ of $p$, and any two lifts of $p$ differ by a constant integer. Moreover, when $p$ is a unit-strip pattern, $p(k) \in [-\frac{1}{2}, \frac{1}{2}]$ and $P(k) \equiv p(k) \pmod{1}$ imply that for any $\ell \in \Z$ and $k \in \{0,\dots, m\}$, landing strictly inside $(-\frac{1}{2}, \frac{1}{2})$ forces the integer $(P(k) - \ell) - p(k) \in (-1, 1)$ to equal~$0$:
\begin{equation}
\label{eq:sheet-pin}
  P(k) - \ell \in \bigl(-\tfrac{1}{2},\; \tfrac{1}{2}\bigr)
  \quad\Longrightarrow\quad
  p(k) = P(k) - \ell.
\end{equation}
Finally, at step $j \in [m]$, when $z_a = +v_j$ and $z_b = -u_j$ with $v_j \ne -u_j$, the lifted increment difference is
\begin{equation}
\label{eq:lifted-step-diff}
  \widetilde{z}_b - \widetilde{z}_a = \begin{cases}
    -d_j & \text{if } d_j < \tfrac{1}{2}, \\
    1 - d_j & \text{if } d_j > \tfrac{1}{2},
  \end{cases}
\end{equation}
with the opposite sign when $(z_a, z_b) = (-u_j, +v_j)$; in particular, $|\widetilde{z}_b - \widetilde{z}_a| = \delta_j \le \delta$. Furthermore, for any distinct $z_a, z_b \in \{v_j, -u_j\}$, replacing $(u_j, v_j, z_a, z_b)$ by $(v_j, u_j, -z_a, -z_b)$ leaves $d_j$ unchanged and maps $(+v_j, -u_j) \mapsto (-v_j, +u_j)$ and $(-u_j, +v_j) \mapsto (+u_j, -v_j)$, exchanging the two cases of~\eqref{eq:lifted-step-diff} for $(v_j, u_j)$ and hence negating the lifted increment difference.

\subsection{Pairwise Non-Crossing Invariants and Crossing Criteria}
\label{subsec:noncrossing}

Working directly on $[0, 1]$, Skutella~\cite{Sku16} proved that for any \emph{three} greedy patterns whose prescribed start or end points stay at least $\frac{1}{4}\delta$ away from the strip boundaries, if the sorting of their endpoints is not a cyclic permutation of the sorting of their starting points, then \emph{some pair among the three} is $\frac{\delta}{2}$-close. In Section~\ref{sec:proof}, however, consecutive backward patterns $p_{2r}$ and $p_{2r+2}$ can have endpoint separation $2\Delta \le \frac{\delta}{2}$, giving us no information on the closeness of $p_{2r+1}$ to the other two patterns. Unwrapping onto $\R$ tracks integer sheets and yields \emph{pairwise} non-crossing invariants directly between two patterns.

\begin{lemma}[Forward--Backward Non-Crossing] \label{lem:fb-unit} Let $p$ be a forward greedy pattern starting at $x \in (-\frac{1}{2}, \frac{1}{2})$ and let $q$ be a backward greedy pattern ending at $w \in [-\frac{1}{2}, \frac{1}{2}]$, with lifts $P$ and $Q$, respectively. If $p$ and $q$ are not $\frac{\delta}{2}$-close, then there exists a unique $\ell \in \Z$ such that \begin{equation} \label{eq:fb-unit} \ell < Q(k) - P(k) < \ell + 1 \qquad \text{for all } k \in \{0, 1, \dots, m\}. \end{equation} Consequently, if $\bigl(Q(0) - P(0)\bigr)\bigl(Q(m) - P(m)\bigr) \le 0$, then $p$ and $q$ are $\frac{\delta}{2}$-close. \end{lemma} \begin{proof} Assume $|q(k) - p(k)| > \frac{\delta}{2}$ for all $k \in \{0, 1, \dots, m\}$. Since $x \in (-\frac{1}{2}, \frac{1}{2})$, $q(0) \in [-\frac{1}{2}, \frac{1}{2}]$, and $|q(0) - x| > \frac{\delta}{2} \ge 0$, we have $q(0) - x \in (-1, 0) \cup (0, 1)$, so $q(0) - x \notin \Z$. Because $Q(0) - P(0) \equiv q(0) - x \pmod{1}$, we also have $Q(0) - P(0) \notin \Z$, so $\ell := \lfloor Q(0) - P(0) \rfloor \in \Z$ is the unique integer such that \[ s_k := Q(k) - P(k) - \ell \] satisfies $s_0 \in (0, 1)$ (any other integer shifts $s_0$ outside $(0, 1)$, giving uniqueness of $\ell$). We show $s_k \in (0, 1)$ by induction on $k$. Fix $j \in [m]$ with $s_{j-1} \in (0, 1)$, and let $z_p, z_q \in \{v_j, -u_j\}$ be the $j$-th steps of $p, q$; by Definition~\ref{def:lifted}, $s_j = s_{j-1} + (\widetilde{z}_q - \widetilde{z}_p)$. If $z_p = z_q$, then $s_j = s_{j-1} \in (0, 1)$. Assume therefore that $z_p \ne z_q$, and write $y_p := p(j - 1)$, $y'_p := p(j) = y_p + z_p$, $y'_q := q(j)$, and $y_q := q(j - 1) = y'_q - z_q$. Since $s_{j-1} \in (0, 1)$ differs from $y_q - y_p \in [-1, 1] \setminus \{0\}$ by an integer, we have $s_{j-1} = y_q - y_p$ if $y_q > y_p$, and $s_{j-1} = (y_q - y_p) + 1$ if $y_q < y_p$. Suppose first that $z_p = +v_j$ and $z_q = -u_j$, so $y'_q - y'_p = (y_q - y_p) - d_j$. Definition~\ref{def:greedy} gives $y_p \le \frac{u_j - v_j}{2}$ and $y'_q \le \frac{v_j - u_j}{2}$, which together with $y_p, y'_q \ge -\frac{1}{2}$ yields \[ y_q - y_p = (y'_q + u_j) - y_p \ge -\tfrac{1 - d_j}{2}, \qquad y'_q - y'_p = y'_q - (y_p + v_j) \le \tfrac{1 - d_j}{2}. \] \begin{itemize}[leftmargin=1.5em] \item If $d_j > \frac{1}{2}$, then $\widetilde{z}_q - \widetilde{z}_p = 1 - d_j \ge 0$ by~\eqref{eq:lifted-step-diff}, so $s_j = s_{j-1} + (1 - d_j) > 0$. Moreover, $\frac{1 - d_j}{2} \le \frac{\delta}{2}$ and $|y_q - y_p|, |y'_q - y'_p| > \frac{\delta}{2}$ force $y_q - y_p > \frac{\delta}{2} \ge 0$ and $y'_q - y'_p < -\frac{\delta}{2} \le 0$. Hence $s_{j-1} = y_q - y_p$, giving $s_j = (y_q - y_p) + 1 - d_j = (y'_q - y'_p) + 1 < 1$. \item If $d_j < \frac{1}{2}$, then $d_j \le \delta$ and $\widetilde{z}_q - \widetilde{z}_p = -d_j$ by~\eqref{eq:lifted-step-diff}, so $s_j = s_{j-1} - d_j < 1$. If $y_q > y_p$, then $s_{j-1} = y_q - y_p > \frac{\delta}{2}$, so $s_j = y'_q - y'_p > \frac{\delta}{2} - \delta = -\frac{\delta}{2}$; combined with $|y'_q - y'_p| > \frac{\delta}{2}$, this forces $s_j > 0$. If $y_q < y_p$, then $s_{j-1} = (y_q - y_p) + 1$, so $s_j = (y'_q - y'_p) + 1$; since $y'_p = y_p + v_j \le \frac{d_j}{2} < \frac{1}{4}$ and $y'_q \ge -\frac{1}{2}$, we get $s_j > \frac{1}{4} > 0$. \end{itemize} For $(z_p, z_q) = (-u_j, +v_j)$, negating both patterns (Lemma~\ref{lem:greedy-basic}(ii)) swaps $(u_j, v_j) \leftrightarrow (v_j, u_j)$, negates $(y_p, y'_p, y_q, y'_q, z_p, z_q)$ and $\widetilde{z}_q - \widetilde{z}_p$, and replaces $(s_{j-1}, s_j)$ by $(1 - s_{j-1}, 1 - s_j)$ (preserving $1 - s_{j-1} \in (0, 1)$ and agreement with $(-y_q) - (-y_p)$ modulo $1$). The first case therefore gives $1 - s_j \in (0, 1)$, i.e., $s_j \in (0, 1)$. Finally, since $Q(k) - P(k) = \ell + s_k \in (\ell, \ell + 1)$ for all $k$, the difference $Q(k) - P(k)$ is strictly positive for all $k$ if $\ell \ge 0$ and strictly negative for all $k$ if $\ell \le -1$; hence its values at $k = 0$ and $k = m$ always have strictly positive product, proving the final claim by contraposition. \end{proof}

\begin{lemma}[Backward--Backward Open-Collar Equivalence] \label{lem:bb-collar} Let $q_a$ and $q_b$ be backward greedy patterns ending at $w_a, w_b \in [-\frac{1}{2}, \frac{1}{2}]$ with $0 < w_b - w_a < 1 - \frac{\delta}{2}$, and let $Q_a, Q_b$ be lifts of $q_a, q_b$ aligned at step~$m$ so that $Q_b(m) - Q_a(m) = w_b - w_a$. Then $q_a$ and $q_b$ are not $\frac{\delta}{2}$-close if and only if \begin{equation} \label{eq:bb-inv} \frac{\delta}{2} < Q_b(k) - Q_a(k) < 1 - \frac{\delta}{2} \qquad \text{for all } k \in \{0, 1, \dots, m\}. \end{equation} In particular, if $Q_b(0) \le Q_a(0)$, then $q_a$ and $q_b$ are $\frac{\delta}{2}$-close. \end{lemma}

\begin{proof}
Write $s_k := Q_b(k) - Q_a(k)$. If~\eqref{eq:bb-inv} holds, then for every $k$ we have $s_k = (q_b(k) - q_a(k)) + N$ for some $N \in \Z$: if $N \le 0$, then $q_b(k) - q_a(k) = s_k - N > \frac{\delta}{2}$, whereas if $N \ge 1$, then $q_b(k) - q_a(k) = s_k - N < (1 - \frac{\delta}{2}) - 1 = -\frac{\delta}{2}$; hence $|q_b(k) - q_a(k)| > \frac{\delta}{2}$ for all $k$.
Conversely, assume $|q_b(k) - q_a(k)| > \frac{\delta}{2}$ for all $k \in \{0, 1, \dots, m\}$. At $k = m$, the bounds $|w_b - w_a| > \frac{\delta}{2}$ and $0 < w_b - w_a < 1 - \frac{\delta}{2}$ give $s_m = w_b - w_a \in (\frac{\delta}{2}, 1 - \frac{\delta}{2})$. We prove $s_k \in (\frac{\delta}{2}, 1 - \frac{\delta}{2})$ by backward induction from $j$ to $j - 1$ ($j \in [m]$). Fix $j \in [m]$ with $s_j \in (\frac{\delta}{2}, 1 - \frac{\delta}{2})$, and let $z_a, z_b \in \{v_j, -u_j\}$ be the $j$-th steps of $q_a, q_b$; by Definition~\ref{def:lifted}, $s_{j-1} = s_j - (\widetilde{z}_b - \widetilde{z}_a)$. If $z_a = z_b$, then $s_{j-1} = s_j \in (\frac{\delta}{2}, 1 - \frac{\delta}{2})$. Assume therefore that $z_a \ne z_b$ (so $v_j \ne -u_j$), and write $y'_a := q_a(j)$, $y'_b := q_b(j)$, $y_a := q_a(j - 1) = y'_a - z_a$, and $y_b := q_b(j - 1) = y'_b - z_b$. Since $s_j \in (\frac{\delta}{2}, 1 - \frac{\delta}{2}) \subseteq (0, 1)$ differs from $y'_b - y'_a \in [-1, 1] \setminus \{0\}$ by an integer, we have $s_j = y'_b - y'_a$ if $y'_b > y'_a$, and $s_j = (y'_b - y'_a) + 1$ if $y'_b < y'_a$.
Suppose first that $y'_b > y'_a$, so $s_j = y'_b - y'_a \in (\frac{\delta}{2}, 1 - \frac{\delta}{2})$. Definition~\ref{def:greedy}(ii) rules out $(z_a, z_b) = (+v_j, -u_j)$, which would give $y'_b \le \frac{v_j - u_j}{2} \le y'_a$, forcing $z_a = -u_j$ and $z_b = +v_j$. Hence $y_b - y_a = (y'_b - v_j) - (y'_a + u_j) = s_j - d_j$:
\begin{itemize}[leftmargin=1.5em]
  \item If $d_j < \frac{1}{2}$, then $d_j \le \delta$ and $\widetilde{z}_b - \widetilde{z}_a = d_j \ge 0$ by~\eqref{eq:lifted-step-diff}, so $s_{j-1} = s_j - d_j = y_b - y_a$. Thus $s_{j-1} \le s_j < 1 - \frac{\delta}{2}$, and $y_b - y_a = s_j - d_j > \frac{\delta}{2} - \delta = -\frac{\delta}{2}$; combined with $|y_b - y_a| > \frac{\delta}{2}$, this yields $s_{j-1} = y_b - y_a > \frac{\delta}{2}$.
  \item If $d_j > \frac{1}{2}$, then $1 - d_j \le \delta$ and $\widetilde{z}_b - \widetilde{z}_a = -(1 - d_j) \le 0$ by~\eqref{eq:lifted-step-diff}, so $s_{j-1} = s_j + (1 - d_j) = (y_b - y_a) + 1$. Thus $s_{j-1} \ge s_j > \frac{\delta}{2}$, and $y_b - y_a = s_j - d_j < (1 - \frac{\delta}{2}) - (1 - \delta) = \frac{\delta}{2}$; combined with $|y_b - y_a| > \frac{\delta}{2}$, this forces $y_b - y_a < -\frac{\delta}{2}$, i.e., $s_{j-1} = (y_b - y_a) + 1 < 1 - \frac{\delta}{2}$.
\end{itemize}
For $y'_b < y'_a$, negating both patterns (Lemma~\ref{lem:greedy-basic}(ii)) swaps $(u_j, v_j) \leftrightarrow (v_j, u_j)$, negates\\ $(y'_a, y'_b, y_a, y_b, z_a, z_b)$ and $\widetilde{z}_b - \widetilde{z}_a$, and replaces $(s_j, s_{j-1})$ by $(1 - s_j, 1 - s_{j-1})$ (preserving $1 - s_j \in (\frac{\delta}{2}, 1 - \frac{\delta}{2})$ and agreement with $(-y'_b) - (-y'_a) > 0$ modulo $1$). The first case therefore gives $1 - s_{j-1} \in (\frac{\delta}{2}, 1 - \frac{\delta}{2})$, i.e., $s_{j-1} \in (\frac{\delta}{2}, 1 - \frac{\delta}{2})$.
Finally, if $q_a$ and $q_b$ are not $\frac{\delta}{2}$-close, then~\eqref{eq:bb-inv} at $k = 0$ gives $Q_b(0) - Q_a(0) = s_0 > \frac{\delta}{2} \ge 0$, proving the final claim by contraposition.
\end{proof}

\section{Proof of Theorem~\ref{thm:main}}
\label{sec:proof}

By the reduction in Section~\ref{subsec:reduction} and Lemma~\ref{lem:exists-half}, Theorem~\ref{thm:main} reduces immediately to instances in which no crossing demand equals $\frac{1}{2}$.

\begin{proposition}
\label{prop:all-ne-half}
Let $m \geq 1$, $u, v \in \R_{\ge 0}^m$ satisfy $u_i + v_i \le 1$ and $u_i + v_i \ne \frac{1}{2}$ for all $i \in [m]$. Then there exists $z \in \cZ(u, v)$ of load change at most $\frac{5}{4}$.
\end{proposition}

\begin{proof}
Let $p_{\mathrm{init}}$ be a backward greedy pattern for $(u, v)$ ending at $0$, and let $x_{\mathrm{init}} := p_{\mathrm{init}}(0) \in [-\frac{1}{2}, \frac{1}{2}]$. If $|x_{\mathrm{init}}| \le \frac{1}{4}$, then Lemma~\ref{lem:single-pattern} gives load change at most $1 + |x_{\mathrm{init}} + 0| \le \frac{5}{4}$ for $p_{\mathrm{init}}$, and we are done.

Suppose therefore that $|x_{\mathrm{init}}| > \frac{1}{4}$. If $x_{\mathrm{init}} < -\frac{1}{4}$, then by negation symmetry (Lemma~\ref{lem:greedy-basic}(ii)), swapping $(u, v) \leftrightarrow (v, u)$ leaves $\delta$ unchanged and turns $-p_{\mathrm{init}}$ into a backward greedy pattern for $(v, u)$ ending at $0$ with $(-p_{\mathrm{init}})(0) = -x_{\mathrm{init}} > \frac{1}{4}$; conversely, by Lemma~\ref{lem:symmetries}(ii), any $z' \in \cZ(v, u)$ of load change at most $\frac{5}{4}$ converts back to $z = -z' \in \cZ(u, v)$ of load change at most $\frac{5}{4}$. We thus reduce to having an anchor backward greedy pattern $p_0$ ending at $0$ with
\[
  \frac{1}{4} < x_0 := p_0(0) \le \frac{1}{2}.
\]

Set $\gamma := \frac{1}{4} - \frac{\delta}{2} > 0$ using~\eqref{eq:delta}. Choose an integer $K \ge 1$ with $2K + 1 \ge \frac{x_0}{\gamma}$, and define
\[
  \Delta := \frac{x_0}{2K + 1} > 0,
\]
so $(2K + 1)\Delta = x_0$, $0 < \Delta \le \frac{1}{4} - \frac{\delta}{2}$, and
\begin{equation}
\label{eq:2KDelta}
  0 < 2K\Delta < x_0 \le \frac{1}{2} < 1 - \frac{\delta}{2}.
\end{equation}
Define grid points $a_r := (2r + 1)\Delta$ and $b_r := -2r\Delta$ for $0 \le r \le K$, so $a_r \in (0, \frac{1}{2})$ for $0 \le r < K$, $a_K = x_0 \in (\frac{1}{4}, \frac{1}{2}]$, and $b_r \in (-\frac{1}{2}, 0]$ for $0 \le r \le K$. Observe that
\[ x_0 + b_K = \Delta, \qquad a_r + b_r = \Delta, \qquad a_r + b_{r+1} = -\Delta \qquad (0 \le r < K). \]
Let $P_0$ be the lift of $p_0$ starting at $P_0(0) = x_0$, and set $\ell_0 := P_0(m) \in \Z$ (an integer since $P_0(m) \equiv p_0(m) = 0 \pmod{1}$). Including $p_0$ at $b_0 = 0$ (whose lift $P_0$ ends at $\ell_0 + b_0$), choose: \begin{itemize}[leftmargin=1.5em] \item for each $1 \le r \le K$, a backward greedy pattern $p_{2r}$ ending at $b_r$, with lift $P_{2r}$ ending at $P_{2r}(m) = \ell_0 + b_r$; \item for each $0 \le r < K$, a forward greedy pattern $p_{2r+1}$ starting at $a_r$, with lift $P_{2r+1}$ starting at $P_{2r+1}(0) = a_r$. \end{itemize} We show directly that either one of $p_1, \dots, p_{2K}$ or a splice of one of the $2K + 1$ cyclic neighbor pairs $(p_0, p_{2K})$, $(p_{2r+1}, p_{2r})$, $(p_{2r+1}, p_{2r+2})$ ($0 \le r < K$) has load change at most $\frac{5}{4}$ (Figure~\ref{fig:staircase}).

\begin{figure}[t]
\centering
\begin{tikzpicture}[>=Latex, font=\small]
  \begin{scope}[xshift=0cm]
    \draw[gray!35] (0,0) -- (3.15,0);
    \draw[->, thick] (0,-0.3) -- (0,4.35) node[above] {$k = 0$};
    \draw[->, thick] (3.15,-0.3) -- (3.15,4.35) node[above] {$k = m$};

    \draw[very thick, black!85] (0,2.25) .. controls (1.02,2.75) and (2.13,3.45) .. (3.15,3.95)
      node[pos=0.66, above left=-1pt] {$P_0$};
    \draw[very thick, red!75!black] (0,2.95) .. controls (1.02,2.85) and (2.13,2.68) .. (3.15,2.55)
      node[pos=0.76, below=2pt] {$P_{2K}$};

    \draw[red!80!black, thick] (0.99,2.83) circle (4.8pt);
    \draw[->, red!80!black, semithick] (1.05,1.88)
      node[below, font=\scriptsize] {$\frac{\delta}{2}$-close splice} -- (1.00,2.65);

    \fill[gray!70] (0,0) circle (1.6pt);
    \node[left] at (-0.12,0) {$0$};

    \fill[blue!70!black] (0,0.60) circle (1.9pt);
    \node[left] at (-0.12,0.60) {$a_0 = \Delta$};

    \fill[black!85] (0,2.25) circle (2.2pt);
    \node[left] at (-0.12,2.25) {$a_K = x_0$};

    \fill[red!75!black] (0,2.95) circle (2.2pt);
    \node[left] at (-0.12,2.95) {$P_{2K}(0)$};

    \fill[red!75!black] (3.15,2.55) circle (2.2pt);
    \node[right] at (3.27,2.55) {$\ell_0 + b_K$};

    \fill[black!85] (3.15,3.95) circle (2.2pt);
    \node[right] at (3.27,3.95) {$\ell_0 + b_0$};

    \node[align=center] at (1.58,-0.95) {\textbf{(a)} Global top check:\\$P_{2K}(0) \ge P_0(0) \implies P_{2K}$ crosses $P_0$};
  \end{scope}

  \begin{scope}[xshift=7.35cm]
    \fill[green!18] (-0.14,1.75) rectangle (0.14,2.75);
    \fill[green!18] (3.41,1.45) rectangle (3.69,3.05);

    \draw[gray!35] (0,0) -- (3.55,0);
    \draw[->, thick] (0,-0.3) -- (0,4.35) node[above] {$k = 0$};
    \draw[->, thick] (3.55,-0.3) -- (3.55,4.35) node[above] {$k = m$};

    \draw[very thick, teal!75!black] (0,3.55) .. controls (1.2,3.42) and (2.35,3.22) .. (3.55,3.05)
      node[pos=0.44, above=1pt] {$P_{2r}$};
    \draw[very thick, teal!75!black] (0,0.90) .. controls (1.2,1.05) and (2.35,1.25) .. (3.55,1.45)
      node[pos=0.44, below=1pt] {$P_{2r+2}$};

    \draw[thick, densely dashed, blue!70!black] (0,1.75) .. controls (1.2,2.55) and (2.35,3.30) .. (3.55,3.80);
    \draw[thick, densely dashed, green!45!black] (0,1.75) .. controls (1.2,1.92) and (2.35,2.10) .. (3.55,2.25)
      node[pos=0.58, above=-1pt, font=\scriptsize] {$P_{2r+1}$};
    \draw[thick, densely dashed, blue!70!black] (0,1.75) .. controls (1.2,1.35) and (2.35,0.98) .. (3.55,0.70);

    \draw[red!80!black, thick] (2.46,3.26) circle (4.2pt);
    \draw[red!80!black, thick] (1.79,1.16) circle (4.2pt);

    \fill[teal!75!black] (0,0.90) circle (2.1pt);
    \node[left] at (-0.16,0.90) {$P_{2r+2}(0)$};

    \fill[blue!70!black] (0,1.75) circle (2.2pt);
    \node[left] at (-0.16,1.75) {$a_r$};

    \fill[green!45!black] (0,2.75) circle (1.8pt);
    \node[left] at (-0.16,2.75) {$a_{r+1}$};

    \fill[teal!75!black] (0,3.55) circle (2.1pt);
    \node[left] at (-0.16,3.55) {$P_{2r}(0)$};

    \fill[blue!70!black] (3.55,0.70) circle (1.9pt);
    \node[right, font=\scriptsize, text=red!75!black] at (3.71,0.70) {crosses $P_{2r+2}$};

    \fill[teal!75!black] (3.55,1.45) circle (2.1pt);
    \node[right] at (3.71,1.45) {$\ell_0 + b_{r+1}$};

    \fill[green!45!black] (3.55,2.25) circle (2.0pt);
    \node[right, font=\scriptsize, text=green!40!black] at (3.71,2.25) {$p_{2r+1}$ wins};

    \fill[teal!75!black] (3.55,3.05) circle (2.1pt);
    \node[right] at (3.71,3.05) {$\ell_0 + b_r$};

    \fill[blue!70!black] (3.55,3.80) circle (1.9pt);
    \node[right, font=\scriptsize, text=red!75!black] at (3.71,3.80) {crosses $P_{2r}$};

    \node[align=center] at (1.78,-0.95) {\textbf{(b)} Transition point $r < K$ (schematic):\\step-$0$ sandwich $P_{2r+2}(0) \le a_r \le P_{2r}(0)$};
  \end{scope}
\end{tikzpicture}
\caption{Direct resolution of the $(2K + 1)$-pattern family. \textbf{(a)}~If $P_{2K}(0) \ge x_0 = P_0(0)$, then $P_{2K}$ crosses $P_0$ between steps $0$ and $m$, so Lemma~\ref{lem:bb-collar} certifies a $\frac{\delta}{2}$-close splice of $(p_0, p_{2K})$. \textbf{(b)}~Otherwise $P_{2K}(0) < a_K$ while $P_0(0) > a_0$, yielding a transition point $r < K$ with $P_{2r}(0) \ge a_r$ and $P_{2r+2}(0) < a_{r+1}$. If $P_{2r+2}(0)$ falls in the left green window $(a_r, a_{r+1})$, then $p_{2r+2}$ wins directly; otherwise $P_{2r+2}(0) \le a_r$, so $P_{2r+1}$ starts at $a_r$ sandwiched between $P_{2r+2}(0)$ and $P_{2r}(0)$, and at step $m$ it either lands in the right green window $[\ell_0 + b_{r+1}, \ell_0 + b_r]$ (where $p_{2r+1}$ wins directly) or crosses one of $P_{2r}, P_{2r+2}$ (certifying a $\frac{\delta}{2}$-close splice by Lemma~\ref{lem:fb-unit}).}
\label{fig:staircase}
\end{figure}

\smallskip 
\noindent\emph{Case A: $P_{2K}(0) \ge x_0$.} Since $x_0 = P_0(0)$, we have $P_{2K}(0) \ge P_0(0)$ at step~$0$, whereas at step~$m$ the lifts are aligned with $P_0(m) - P_{2K}(m) = (\ell_0 + 0) - (\ell_0 + b_K) = 2K\Delta \in (0, 1 - \frac{\delta}{2})$ by~\eqref{eq:2KDelta}. By Lemma~\ref{lem:bb-collar}, $p_{2K}$ and $p_0$ are $\frac{\delta}{2}$-close. Splicing $p_0$ (starting at $x_0$) with $p_{2K}$ (ending at $b_K = -2K\Delta$) via Lemma~\ref{lem:splice} yields $z \in \cZ(u, v)$ of load change at most \[ 1 + \tfrac{\delta}{2} + |x_0 + b_K| = 1 + \tfrac{\delta}{2} + \Delta \le 1 + \tfrac{\delta}{2} + \bigl(\tfrac{1}{4} - \tfrac{\delta}{2}\bigr) = \tfrac{5}{4}. \] 

\smallskip \noindent\emph{Case B: $P_{2K}(0) < x_0 = a_K$.} Consider $g(r) := P_{2r}(0) - a_r$ for $0 \le r \le K$. Since $g(0) = x_0 - \Delta = 2K\Delta > 0$ and $g(K) = P_{2K}(0) - a_K < 0$, letting $r + 1 \in \{1, \dots, K\}$ be the first index where $g$ becomes negative gives a transition point $r \in \{0, 1, \dots, K - 1\}$ with \[ P_{2r}(0) \ge a_r \qquad \text{and} \qquad P_{2r+2}(0) < a_{r+1}. \] We resolve this according to $P_{2r+2}(0)$ and $P_{2r+1}(m)$: 
\begin{itemize}[leftmargin=1.5em] 
    \item \emph{Subcase B1: $P_{2r+2}(0) > a_r$.} Then $P_{2r+2}(0) \in (a_r, a_{r+1}) \subset (0, \frac{1}{2}) \subset (-\frac{1}{2}, \frac{1}{2})$, so~\eqref{eq:sheet-pin} with $\ell = 0$ gives $p_{2r+2}(0) = P_{2r+2}(0) \in (a_r, a_{r+1})$. Since $a_r + b_{r+1} = -\Delta$ and $a_{r+1} + b_{r+1} = \Delta$, we have $|p_{2r+2}(0) + b_{r+1}| < \Delta \le \frac{1}{4}$, so Lemma~\ref{lem:single-pattern} applied to $p_{2r+2}$ gives load change at most $1 + |p_{2r+2}(0) + b_{r+1}| \le \frac{5}{4}$. 
    \item \emph{Subcase B2: $P_{2r+2}(0) \le a_r$.} Now $P_{2r+1}$ starts at $P_{2r+1}(0) = a_r$, sandwiched between $P_{2r+2}(0)$ and $P_{2r}(0)$. Compare $P_{2r+1}(m)$ against $[P_{2r+2}(m), P_{2r}(m)] = [\ell_0 + b_{r+1}, \ell_0 + b_r]$: 
    \begin{itemize}[leftmargin=1.3em] 
        \item If $P_{2r+1}(m) < P_{2r+2}(m)$, then $(P_{2r+2}(0) - P_{2r+1}(0))(P_{2r+2}(m) - P_{2r+1}(m)) \le 0$, so $p_{2r+1}$ and $p_{2r+2}$ are $\frac{\delta}{2}$-close by Lemma~\ref{lem:fb-unit}. Since $|a_r + b_{r+1}| = \Delta \le \frac{1}{4} - \frac{\delta}{2}$, splicing $(p_{2r+1}, p_{2r+2})$ via Lemma~\ref{lem:splice} gives load change at most $1 + \frac{\delta}{2} + \Delta \le \frac{5}{4}$. 
        \item If $P_{2r+1}(m) > P_{2r}(m)$, then $(P_{2r}(0) - P_{2r+1}(0))(P_{2r}(m) - P_{2r+1}(m)) \le 0$, so $p_{2r+1}$ and $p_{2r}$ are $\frac{\delta}{2}$-close by Lemma~\ref{lem:fb-unit}. Since $|a_r + b_r| = \Delta \le \frac{1}{4} - \frac{\delta}{2}$, splicing $(p_{2r+1}, p_{2r})$ via Lemma~\ref{lem:splice} gives load change at most $1 + \frac{\delta}{2} + \Delta \le \frac{5}{4}$. 
        \item Otherwise, $P_{2r+1}(m) - \ell_0 \in [b_{r+1}, b_r] \subset (-\frac{1}{2}, 0] \subset (-\frac{1}{2}, \frac{1}{2})$, so~\eqref{eq:sheet-pin} with $\ell = \ell_0$ gives $p_{2r+1}(m) = P_{2r+1}(m) - \ell_0 \in [b_{r+1}, b_r]$. Since $a_r + b_{r+1} = -\Delta$ and $a_r + b_r = \Delta$, we have $|a_r + p_{2r+1}(m)| \le \Delta \le \frac{1}{4}$, and Lemma~\ref{lem:single-pattern} applied to $p_{2r+1}$ gives load change at most $1 + |a_r + p_{2r+1}(m)| \le \frac{5}{4}$. \qedhere
    \end{itemize}
\end{itemize}
\end{proof}

\begin{proof}[Proof of Theorem~\ref{thm:main}]
By the reduction in Section~\ref{subsec:reduction}, it suffices to find $z \in \cZ(u, v)$ of load change at most $\frac{5}{4}$ for any $m \ge 1$ and $u, v \in \R_{\ge 0}^m$ satisfying $u_i + v_i \le 1$ ($i \in [m]$). If $u_{i_0} + v_{i_0} = \frac{1}{2}$ for some $i_0 \in [m]$, Lemma~\ref{lem:exists-half} applies; otherwise Proposition~\ref{prop:all-ne-half} applies.
\end{proof}

\section*{Acknowledgments}

Large language model tools (Gemini) were used during this project to assist with the Lean~4 formalization and with drafting and editing portions of the manuscript; the author takes full responsibility for all mathematical content, proofs, and text.



\begin{thebibliography}{9}

\bibitem{CS94}
S.~Cosares and I.~Saniee.
\newblock An optimization problem related to balancing loads on {SONET} rings.
\newblock \emph{Telecommunication Systems}, 3(2):165--181, 1994.

\bibitem{Dau22}
K.~D\"aubel.
\newblock An improved upper bound for the ring loading problem.
\newblock \emph{SIAM Journal on Discrete Mathematics}, 36(2):867--887, 2022.

\bibitem{Lean4}
L.~de~Moura and S.~Ullrich.
\newblock The {Lean~4} theorem prover and programming language.
\newblock In \emph{Automated Deduction -- CADE 28}, volume 12699 of \emph{Lecture Notes in Computer Science}, pages 625--635. Springer, 2021.

\bibitem{GGTW26}
B.~Georgiev, J.~G\'omez-Serrano, T.~Tao, and A.~Z.~Wagner.
\newblock Mathematical discovery and exploration can be done at scale.
\newblock \emph{Proceedings of the National Academy of Sciences}, 123(40):e2536158123, 2026.
\newblock Preprint: \texttt{arXiv:2511.02864}, 2025.

\bibitem{Mathlib}
The {mathlib} Community.
\newblock The {Lean} mathematical library.
\newblock In \emph{Proceedings of the 9th ACM SIGPLAN International Conference on Certified Programs and Proofs (CPP 2020)}, pages 367--381. ACM, 2020.

\bibitem{SSW98}
A.~Schrijver, P.~Seymour, and P.~Winkler.
\newblock The ring loading problem.
\newblock \emph{SIAM Journal on Discrete Mathematics}, 11(1):1--14, 1998.

\bibitem{Sku16}
M.~Skutella.
\newblock A note on the ring loading problem.
\newblock \emph{SIAM Journal on Discrete Mathematics}, 30(1):327--342, 2016.

\end{thebibliography}
\end{document}